\documentclass[conference,a4paper]{IEEEtran}
\IEEEoverridecommandlockouts 

\usepackage{cite}
\usepackage{amsmath,amssymb,amsfonts}
\usepackage{algorithmic}
\usepackage{graphicx}
\usepackage{textcomp}
\usepackage{xcolor}
\usepackage{subcaption} 
\usepackage{multirow}
\usepackage{balance}
\usepackage{booktabs}
\usepackage{array}
\usepackage{acro}
\usepackage[acronym]{glossaries}
\usepackage[normalem]{ulem}
\usepackage[bookmarks=false,hidelinks]{hyperref}

\DeclareAcronym{rt}{short = RT, long = Ray Tracing}
\DeclareAcronym{em}{short = EM, long = Electromagnetic}
\DeclareAcronym{tx}{short = TX, long = Transmitter}
\DeclareAcronym{rx}{short = RX, long = Receiver}
\DeclareAcronym{dmimo}{short = D-MIMO, long = Distributed Multiple-Input Multiple-Output}
\DeclareAcronym{nlos}{short = nLoS, long = non-line-of-sight}
\DeclareAcronym{csi}{short = CSI, long  = Channel State Information}
\DeclareAcronym{ml}{short = ML, long = Machine Learning}
\DeclareAcronym{cnn}{short = CNN, long = Convolutional Neural Network}
\DeclareAcronym{lstm}{short = LSTM, long = Long Short-Term Memory}
\DeclareAcronym{mae}{short = MAE, long = Mean Absolute Error}
\DeclareAcronym{rmse}{short = RMSE, long = root-mean-square error}
\DeclareAcronym{cat}{short = CATLoc, long = Cross-Array and Temporal Self-Attention Localizer}
\DeclareAcronym{sota}{short = SOTA, long = state-of-the-art}
\DeclareAcronym{tips}{short = TIPS, long = Transformer-based Indoor Positioning System}
\DeclareAcronym{ln}{short = LN, long = Layer Normalization}
\DeclareAcronym{pdp}{short = PDP, long = Power-Delay Profile}
\DeclareAcronym{isac}{short = ISAC, long  = Integrated Sensing and Communication}
\DeclareAcronym{mmimo}{short = mMIMO, long  = Massive Multiple-Input Multiple-Output}
\DeclareAcronym{ofdm}{short = OFDM, long  = Orthogonal Frequency-Division Multiplexing}
\DeclareAcronym{snr}{short = SNR, long  = Signal-to-Noise Ratio}
\DeclareAcronym{bs}{short = BS, long = Base Station}
\DeclareAcronym{bw}{short = BW, long = bandwidth}
\DeclareAcronym{cf}{short = CF, long = cell-free}
\DeclareAcronym{mams}{short = MAMS, long  = Multi-antenna Multi-subcarrier}
\DeclareAcronym{wac}{short = WAC, long  = Weighted Antenna Combination}
\DeclareAcronym{mamswac}{short = MAMS-WAC, long  = Multi-antenna Multi-subcarrier Weighted Antenna Combination}
\DeclareAcronym{dl}{short = DL, long = Deep Learning}
\DeclareAcronym{idft}{short = IDFT, long = Inverse Discrete Fourier Transform}
\DeclareAcronym{cfr}{short = CFR, long = Channel Frequency Response}
\DeclareAcronym{cir}{short = CIR, long = Channel Impulse Response}
\DeclareAcronym{bnr}{short = BNR, long = Breathing-to-Noise Ratio}
\DeclareAcronym{mrc}{short = MRC, long = Maximum Ratio Combining}
\DeclareAcronym{ula}{short = ULA, long = Uniform Linear Array}
\DeclareAcronym{rr}{short = RR, long = Respiration Rate}
\DeclareAcronym{mpc}{short = MPC, long = Multi-path Component}
\DeclareAcronym{gt}{short = GT, long = Ground Truth}
\DeclareAcronym{los}{short = LOS, long = Line-of-Sight}
\DeclareAcronym{mlp}{short = MLP, long = Multi-Layer Perceptron}
\DeclareAcronym{mocap}{short = Mocap, long = Motion Capture}
\DeclareAcronym{ssir}{short = SSIR, long = Sensing-Signal-to-Interference Ratio}
\DeclareAcronym{bpm}{short = BPM, long = beats per minute}
\DeclareAcronym{6g}{short = 6G, long = sixth-generation}
\DeclareAcronym{sass}{short = SASS, long = Single Antenna Single Subcarrier}
\DeclareAcronym{sams}{short = SAMS, long = Single Antenna Multiple Subcarrier}
\DeclareAcronym{sac}{short = SAC, long = Sensing Antenna Count}
\DeclareAcronym{mure}{short = MM-MURE, long = MMwave-based MUlti-subject REspiration monitoring}
\DeclareAcronym{mafe}{short = MAFE, long = Multi-Antenna Feature Extractor}
\DeclareAcronym{rwr}{short = RWR, long = Respiration Waveform Regressor}
\DeclareAcronym{ap}{short = AP, long = Access Point}
\DeclareAcronym{ue}{short = UE, long = User Equipment}
\DeclareAcronym{sp}{short = SP, long = Signal Processing}
\DeclareAcronym{ran}{short = RAN, long = Radio Access Network}
\DeclareAcronym{gpu}{short = GPU, long = Graphics Processing Unit}
\DeclareAcronym{cpu}{short = CPU, long = Central Processing Unit}
\DeclareAcronym{bn}{short = BN, long = Batch Normalization}
\DeclareAcronym{relu}{short = ReLU, long = Rectified Linear Unit}
    
\begin{document}
\title{\acs{cat}: Cross-Array and Temporal Self-Attention for CSI-based Indoor Localization\\

\thanks{The research of G. Mystriotis, R. Chattopadhyay and L. Schuhmacher was conducted as part of the SpecX (101226491), SMARTTEST (101167834) and 6G-DALI (101192750) projects, respectively, funded by the European Union. The work of R.M. Alonso and Z. Cui is supported by the Research Foundation – Flanders (FWO), Senior Postdoctoral Fellowship under Grant Nos. 1211926N and 12AFN26N, respectively.}
}
 
\author{\IEEEauthorblockN{Georgios Mystriotis\IEEEauthorrefmark{1}, Rudranil Chattopadhyay\IEEEauthorrefmark{1}\IEEEauthorrefmark{2}, Luisa Schuhmacher\IEEEauthorrefmark{1}, \\
Rodney Martinez Alonso\IEEEauthorrefmark{1}\IEEEauthorrefmark{2}, Zhuangzhuang~Cui\IEEEauthorrefmark{1}\IEEEauthorrefmark{2}, and Sofie Pollin\IEEEauthorrefmark{1}\IEEEauthorrefmark{2}}
\IEEEauthorblockA{
\IEEEauthorrefmark{1}WaveCoRE, Department of Electrical Engineering (ESAT), KU Leuven, Belgium\\
\IEEEauthorrefmark{2}imec, Kapeldreef 75, 3001 Leuven, Belgium\\}
Email: \texttt{\{firstname.lastname\}@kuleuven.be}, \texttt{\{firstname.lastname\}@imec.be}}

\maketitle
\begin{abstract}
\label{abstract}
Deep learning has made Channel State Information fingerprinting one of the most accurate approaches for indoor localization, yet remains prone to occasional large errors because a channel acquisition can be corrupted. We argue that these outliers can be suppressed by supplementing a snapshot with spatio-temporal context from distributed arrays. We propose CATLoc, a Transformer that generates per-array tokens, uses them to perform cross-array attention within each snapshot, followed by temporal attention. On a predefined trajectory in a ray-traced indoor environment, CATLoc reduces mean error by $48\%$ relative to state-of-the-art Transformer-based Indoor Positioning System (TIPS) model, which only uses temporal context. An analysis on the impact of spatial context on top of TIPS, attributes $50\%$ of this improvement to per-array tokenization and $34\%$to cross-array attention. Compared to single-snapshot CNN baseline with inference of 2.2 ms, CATLoc reduces maximum error by $66\%$, while maintaining inference times under 10 ms on CPU.
\end{abstract}

\begin{IEEEkeywords}
Indoor localization, channel state information, fingerprinting, transformer, self-attention, distributed MIMO.
\end{IEEEkeywords}
\section{Introduction and Related Work}
\label{introduction}
Accurate localization is a prerequisite for indoor use cases such as robot navigation and location-aware services, where satellite positioning is unavailable~\cite{9159543}. Severe multipath fading and \acl{nlos} conditions in complex indoor environments limit the performance of traditional positioning techniques (e.g. 2D-MUSIC). \ac{ml} fingerprinting paired with \ac{dmimo} systems, can map complex channel signatures to physical coordinates with centimeter-level accuracy~\cite{9781422}.

Most fingerprinting systems estimate the position from a single-channel acquisition, which can be corrupted by small-scale fading, multipath, and blockage. The resulting outliers are hidden by commonly reported mean and median errors, although the worst case determines the reliability of a localization system. \ac{dmimo} setups mitigate this through spatial diversity~\cite{10478548, 9781422}, but still treat each snapshot in isolation, ignoring that the \acf{ue} moves along a trajectory. Exploiting this temporal dimension can further improve robustness. 

Several \acf{sota} works have added temporal context to \ac{csi} localization, however, they can only implicitly capture the spatial diversity of \ac{dmimo} systems. Zhang~\textit{et al.}~\cite{s21175776} apply a 1-D \acf{cnn} followed by \ac{lstm} layers to \ac{csi} collected along trajectories, reaching a mean error of $0.74$\,m, $46\%$ lower than fingerprinting from stationary locations. Wang~\textit{et al.}~\cite{Wang2024} propose a \ac{cnn}-\ac{lstm} model that exploits frequency-temporal relationships in data to improve localization accuracy, reaching 1.4m of mean error. SAMFI~\cite{Nkabiti2021} replaces recurrence with self-attention over time-series \ac{csi}, raising reference-point classification accuracy over an \ac{lstm} from $82.6\%$ to $86.5\%$. \acf{tips}~\cite{tips} decodes current position from preceding \ac{csi} and direction-of-arrival features of a route with a causally masked Transformer, keeping all positioning errors within $20$\,cm compared to prior models.

The spatial structure of distributed receivers has been addressed more directly by a few works. GTCN~\cite{10838284} models access points as nodes of a graph with edge weights set by their inverse distance, followed by temporal convolution over three time steps, and reaches a mean error of $0.53$\,m. However, its mixing across receivers is limited by deployment geometry and does not adapt to dynamic channels. Masrur~\textit{et al.}~\cite{11313538} embed \acp{pdp} of $18$ distributed sensors as a separate token and apply self-attention across sensors. They show that per-sensor tokenization outperforms tokenizing over time samples, reaching a p-$90$ error of $0.39$\,m in simulation. Their model, however, operates on a single snapshot and \acp{pdp}, thus discarding angular information across receiver antennas. 

To the best of our knowledge, no prior work combines per-array tokens preserving each array's spatial information, content-dependent attention across arrays, and attention over a window of snapshots. Our contributions are as follows:
\begin{itemize}
\item We propose \acf{cat}, a Transformer for windowed-\ac{csi} 2D-localization with distributed \acp{ula}. Tokens are generated using a per-array \ac{cnn} that preserves the antenna axis, and a cross-array self-attention stage enables arrays to exchange information within each snapshot. Then, a temporal stage attends over the observation window, using a bidirectional mask over every $i_{th}$ prefix, which includes the snapshots of the window with indices $0 \ldots i$.
\item We construct an ablation ladder and use it to decompose the gap between the \ac{sota} \ac{tips} and proposed \ac{cat}. The results indicate that per-array tokenization reduces the error by $50\%$ and cross-array attention by a further $34\%$, with per-window prefix bidirectional masking, instead of \ac{tips}'s causal masking, lowering it by an extra 15\%. 
\item We evaluate all models on identical windows of a predefined trajectory, with emphasis on the tail of error distribution. \acs{cat} achieves the best maximum error, \ac{mae} and \ac{rmse} performance.
Additionally, CPU latency measurements show \ac{cat} produces a position estimate in under $10$\,ms, supporting real-time deployment \cite{etsi122261}.
\end{itemize}

\section{Proposed \ac{cat} Framework}
\label{sec:system}
We perform localization using a time-series of $N$ \ac{csi} snapshots in an indoor environment. There are $U$ \acp{ula}, each equipped with $A$ antenna elements, distributed across the room, jointly observing one mobile \ac{ue} with an omnidirectional antenna over an OFDM link with $S$ subcarriers.

\subsection{Input Representation}
\label{subsec:input_rep}
Two lightweight preprocessing steps are used. First, each (snapshot, array) slice is normalized by its RMS magnitude,
\begin{equation}
  \tilde{\mathbf{H}}_t[u] = \frac{\mathbf{H}_t[u]}
  {\sqrt{\tfrac{1}{AS}\sum_{a,s} \lvert \mathbf{H}_t[u,a,s] \rvert^2}}.
  \label{eq:rms}
\end{equation}
This removes absolute received power dominated by path loss, while preserving relative amplitudes and phases across antennas and subcarriers, encoding propagation geometry. Second, the normalized complex tensor is split into its real and imaginary parts, stacked as two real-valued channels: $(\Re\{\tilde{\mathbf{H}}_t\},\; \Im\{\tilde{\mathbf{H}}_t\}) \in \mathbb{R}^{U \times 2 \times A \times S}$, and fed to \ac{cat}.

At snapshot $t$, the channel is a complex tensor $\mathbf{H}_t \in \mathbb{C}^{U \times A \times S}$. The system observes a sliding window of $N$ most recent snapshots,
\begin{equation}
  \mathcal{X}_t = \left( \mathbf{H}_{t-N+1}, \ldots, \mathbf{H}_t \right),
  \label{eq:window}
\end{equation}
and estimates the \ac{ue} position $\mathbf{p}_t \in \mathbb{R}^2$ at the final snapshot of the window. The additional $N-1$ snapshots provide context, enabling the model to account for previous fingerprints and suppress localization errors.
Formally, a model is a mapping $f_\theta : \mathcal{X}_t \mapsto \hat{\mathbf{p}}_t$. It also produces an estimate $\hat{\mathbf{p}}_{t-N+1+i}$ at every window index $i$ from snapshots $0,\ldots,i$; these serve only as auxiliary training targets, and only index $N$ is evaluated.

\subsection{Model Architecture}
\label{sec:arch}
\begin{figure}[htbp]
\centering
\includegraphics[width=\columnwidth]{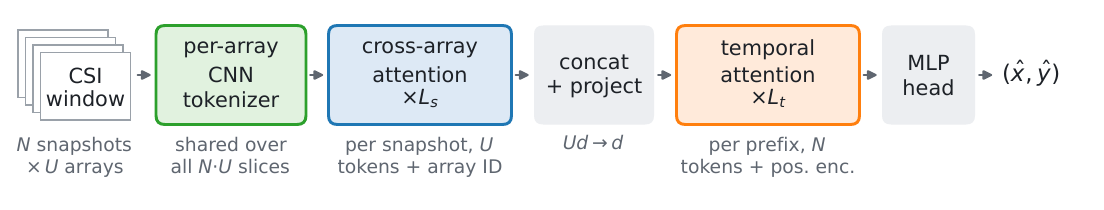}
\caption{CATLoc Architecture Overview.}
\label{fig:arch}
\end{figure}

The proposed architecture, referred to as \ac{cat} and illustrated in Fig.~\ref{fig:arch}, processes an observation window in two attention stages: the $U$ arrays within each snapshot first exchange information, then the temporal dimension is processed.

\subsubsection{Per-Array Tokenizer}
\label{subsec:per_array}

Each pre-processed slice $\mathbf{h}_t[u] \in \mathbb{R}^{2 \times A \times S}$ is embedded independently by a lightweight depthwise-separable \ac{cnn} whose weights are shared across arrays and snapshots. The network contains three blocks, increasing number of convolution channels ($2 \rightarrow 8 \rightarrow 16 \rightarrow 32$), each applying a stride of $2$ along subcarrier axis. The resulting feature map is reduced to $A \times 6$ by adaptive average pooling and linearly projected to model dimension $d$. Only the subcarrier axis is downsampled, since $A = 8$ antennas form the scarce dimension carrying angular information. Keeping antenna axis at full resolution ensures that every $3\times3$ kernel operates on neighboring antennas.

\subsubsection{Cross-Array Attention}
\label{subsec:cross_array}
After per-array tokenization, $U$ tokens of each snapshot are stacked. A learned array embedding is added to each of them, processing the resulting sequence along array axis by a Transformer encoder with $L_s$ pre-\ac{ln} layers. This stage is crucial, since flat per-snapshot embeddings capture inter-array relationships only implicitly, through fixed linear mixing. Cross-array attention, in contrast, conditions representation of array $i$ on observations of array $j$, using feature-dependent weights that adapt to each snapshot.

\subsubsection{Temporal Stage and Readout}

Sinusoidal positional encodings are then added to the $N$ snapshot tokens, processed by a second Transformer encoder with $L_t$ pre-\ac{ln} layers, and a two-layer MLP head maps the readout token to position $(x,y)$ relative to the map's center. \ac{tips} processes the window in a single pass with a causal attention mask, with each token attending only to itself and earlier tokens. Each estimate thus depends only on snapshots $1,\ldots,i$, but the representation of every earlier snapshot $j$ is also built from snapshots $1,\ldots,j$ alone and is never refined by later observations. On the contrary, \ac{cat} removes the mask, so that every snapshot attends to every other. For each index $i$, the temporal encoder is run once over snapshots $1,\ldots,i$ to produce an estimate at index $i$, thus maintaining causality. All passes share the same weights, so each term of Eq.~\eqref{eq:loss} becomes an independent localization problem over a shorter window, and the same model is trained at every window length from $1$ to $N$. This costs one temporal-encoder pass per index during training. At inference, only index $N$ is needed, so a single pass over the full window suffices.

\section{Experimental Setup}
\label{sec:setup}
In this section, the \ac{rt} setup used to generate \ac{csi} data and subsequent data processing steps are discussed.
\subsection{Ray Tracing Setup}
\label{subsec:RT}
The digital model of ESAT WaveCoRe Group's MIMO Lab at KU Leuven is designed in Blender 4.2LTS \cite{blender}, with dimensions $7.6 \times 10.5 \times 3.1$ m\textsuperscript{3}. The timestamped-\ac{csi} data is generated in the digital model using \ac{rt} with Sionna-RT \cite{sionnart}. It consists of several scatterers characterized by different materials, listed in Table \ref{tab:materials_list} 

with respective relative permittivity ($\epsilon_r$) and conductivity ($\rho$) values, determined using Eq. \eqref{eq:material_properties}:
\begin{equation}
\varepsilon_r = a \cdot f_{\mathrm{carrier}}^{b},
\qquad
\sigma = c \cdot f_{\mathrm{carrier}}^{d},
\label{eq:material_properties}
\end{equation}
where $f_{carrier}$ is the carrier frequency in GHz, and $a, b, c$ and $d$ are constants characterizing the material \cite{itur}.

\begin{table}[htbp]
\caption{Material properties of scatterers at 2.61 GHz.}
\centering
\begin{tabular}{lcc}
\toprule
\textbf{Material Type} &
\textbf{Relative Permittivity ($\epsilon_r$)} &
\textbf{Conductivity ($\rho$) [S/m]} \\
\midrule
Concrete       & 5.240 & 0.098 \\
Plasterboard   & 2.730 & 0.021 \\
Wood           & 1.990 & 0.013 \\
Glass          & 6.310 & 0.013 \\
Ceiling board  & 1.480 & 0.003 \\
Marble         & 7.074 & 0.013 \\
Metal          & 1.000 & 0.000 \\
\bottomrule
\end{tabular}
\label{tab:materials_list}
\end{table}

\begin{figure}[htbp]
\centerline{\includegraphics[scale = 0.4]{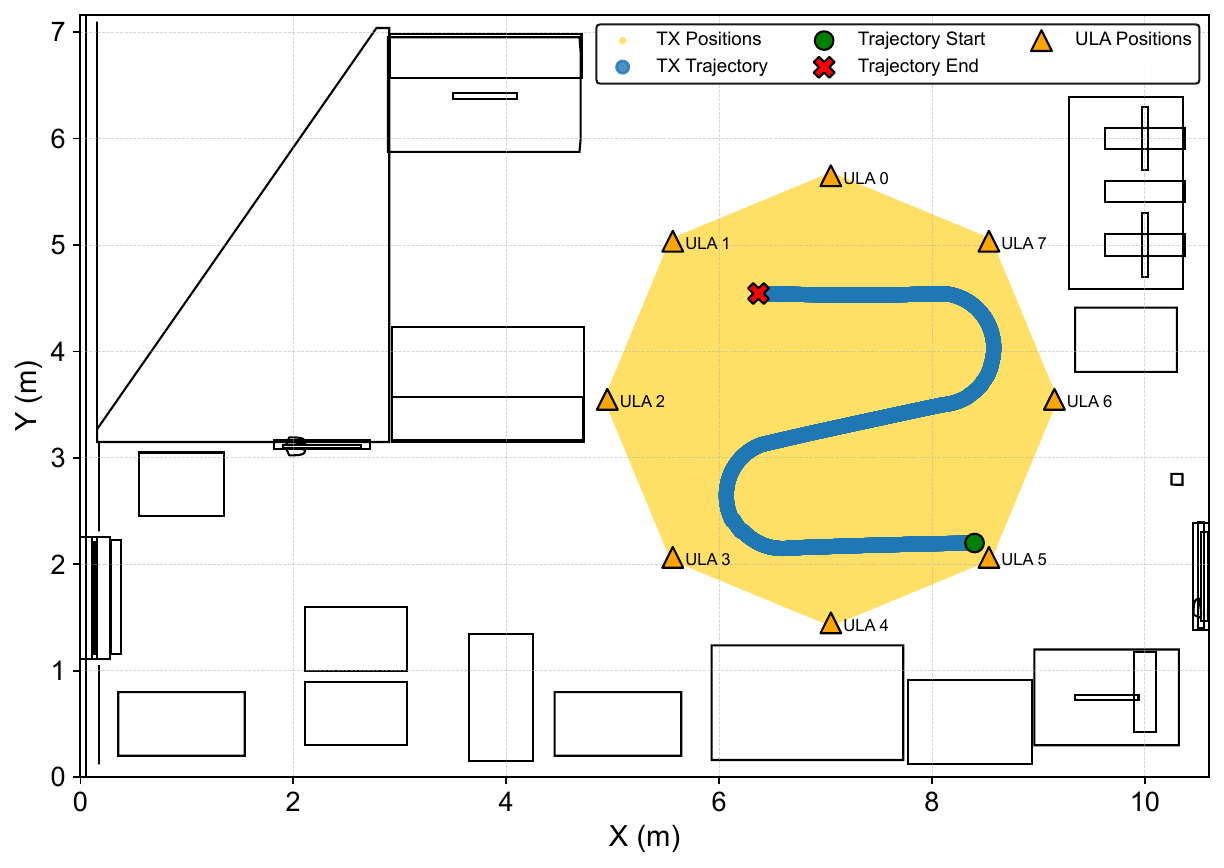}}
\caption{Real-world environment replicated in Blender showing distributed \acp{ula} and \ac{ue} trajectory.}
\label{rt_sionna_scene}
\end{figure}

In this paper, $U = 8$, $A = 8$, and $S = 100$ are used, with the subcarriers spanning $18$\,MHz around a carrier frequency of $2.61$\,GHz. The simulation environment, shown in Fig. \ref{rt_sionna_scene}, consists of eight 1$\times$8 \acp{ula} placed in an octagonal arrangement, covering an area of 12.5\,m$^2$. The single-antenna \ac{ue} is successively placed at uniformly spaced locations (resolution of 1\,cm) inside the octagon, yielding 124,733 \ac{ue} positions. To build the octagon's radio map (in yellow), \ac{rt} is performed and \ac{csi} is captured at these locations. Additionally, a new run of \ac{rt} is performed, wherein the \ac{ue} moves on a trajectory (in blue), and the corresponding \ac{csi} is captured.

\subsection{Data and Splits}
\label{subsec:data}
Training and validation data are drawn from the octagon radio map. 
Since the map is a static grid, several trajectories are synthesized by generating $100$ momentum-smoothed random walks of $2\,000$ steps each, with a step size of $1$\,cm. Each walk is then segmented into windows of $N$ snapshots. The data are split at the trajectory level, and not the window level, so overlapping windows cannot appear in both sets. $50$ walks are used for training and $50$ for validation. Since \ac{cnn} is a single-snapshot model, it is trained directly on the mapped positions, but tested on the same windows as other models.

The test set consists of a predefined trajectory excluded from training and validation data. All mapped positions within $1$\,cm of the test track are removed before a walk is synthesized. The test track contains $1\,000$ snapshots and yields $1\,000 - N + 1$ windows. All cross-$N$ comparisons in Section~\ref{sec:results} are computed on the $979$ scored records common to all runs.

\subsection{Loss Function}
\ac{cat} trains with Huber (smooth $\ell_1$) loss with transition point $\beta$, weighted with $w_i$ across window index $i$ $\in [1, \ldots, N]$,
\begin{equation}
  \mathcal{L} = \sum_{i=1}^{N} w_i \cdot \,
  \mathrm{Huber}_\beta\!\left( \hat{\mathbf{p}}_i, \mathbf{p}_i \right),
  \qquad \sum_i w_i = 1 .
  \label{eq:loss}
\end{equation}
Before normalization, the scored index is assigned unit weight, while the remaining indices share a fixed auxiliary budget $\alpha$, allocated in proportion to their proximity to the scored index. Fixing the total auxiliary weight, rather than the weight per index, keeps the share of the scored index at $1/(1+\alpha)$ regardless of $N$. We set $\alpha=1$, to equally weight the importance of the current prediction and the context.

\subsection{Model and Training Configuration}
\label{subsec:training}
After testing several configurations, we choose the following hyperparameters for all models to strike a balance between accuracy and complexity. We use a model dimension of $d = 256$, $4$ attention heads, a feed-forward dimension of $512$ in every encoder layer, and a dropout rate of $0.1$. \ac{cat} uses $L_s = 2$ cross-array layers and $L_t = 4$ temporal layers; Temporal and Linear-Token ablations use the same $L_t$. \ac{tips} uses $4$ heads and a dropout rate of $0.2$ \cite{tips}\, but $4$ layers rather than $3$, to match the depth of other models (Section~\ref{sec:ablations}). The \ac{cnn} ablation uses a $256$-dimensional per-array feature and a hidden layer of width $512$. 
All models are trained for $50$ epochs using AdamW with a learning rate of $10^{-4}$ and weight decay of $10^{-4}$, cosine learning-rate schedule decaying to $10^{-6}$, batch size of $64$, gradient clipping at unit norm, and Huber parameter of $\beta = 10^{-2}$. The checkpoint with the lowest validation loss is retained for testing.

\subsection{Ablation Ladder and External Baseline}
\label{sec:ablations}
To decompose the gap between \ac{cat} amd \ac{sota} into individually measured components, a $4$-model ablation ladder is presented in Table~\ref{tab:components}. All models share the input discussed in Section~\ref{sec:system}, the output head, the loss, and the optimization schedule unless otherwise specified.

\begin{table}[htbp]
\centering
\scriptsize
\caption{Ablation Ladder}
\label{tab:components}
\setlength{\tabcolsep}{3.5pt}
\begin{tabular}{llllll}
\toprule
\textbf{Models} & \textbf{Tokenizer} & \textbf{Cross-array} & \textbf{Temporal Stage} & \textbf{Norm.} \\
\midrule
\textbf{A:} \textbf{\ac{cat} (ours)} & \textbf{per-array \ac{cnn}}   & \textbf{self-attention} & \textbf{per-prefix}   & \textbf{pre-\ac{ln}} \\
B: Temporal      & per-array \ac{cnn}   & concat+proj.   & per-prefix   & pre-\ac{ln} \\
C: Linear-Token         & one flat linear & ---            & per-prefix   & pre-\ac{ln} \\
D: \ac{tips}~\cite{tips}   & one flat linear & ---            & causal mask  & post-\ac{ln} \\
\midrule
E: \ac{cnn}                & per-array \ac{cnn}   & concat+proj.   & none         & --- \\
\bottomrule
\end{tabular}
\end{table}

Model B removes the cross-array attention stage and leaves everything else unchanged, so its difference to A isolates the contribution of cross-array attention. Model C additionally replaces the per-array tokenizer and the array merge with a single linear projection of the flattened snapshot, so no array identity reaches the temporal stage, isolating the value of per-array tokenization. Model D (\ac{tips}~\cite{tips}) is the external baseline. We retain its defining properties, a single flat linear embedding of the entire snapshot, a causal attention mask, post-\ac{ln} blocks, and the published head count and dropout rate, and adapt it to our task. Its classifier is replaced by a linear regression head, receiving the same I/Q input as the other models instead of magnitude only. The MUSIC branch is omitted so that all models differ only in architecture. The flattened snapshot ($12\,800$ values) is projected to dimension $d$ rather than used as a $1792$-dimensional token, and the optimizer and schedule are shared with the other models. We also use $4$ layers instead of the published $3$, matching $L_t$, so that it is compared with C at the same depth. E sits outside the ladder, keeping the convolutional front end but estimates the position from the most recent snapshot alone, bounding from below what temporal processing of any kind contributes.

\section{Results}
\label{sec:results}
We benchmarked \ac{cat} against all four models on the predefined test trajectory described in Section~\ref{sec:setup} and report the absolute localization error at the scored snapshot. Localization accuracy is measured by the Euclidean error $e_t = \lVert \hat{\mathbf{p}}_t - \mathbf{p}_t \rVert_2$ at the scored index.

\subsection{Localization Accuracy}
\begin{figure}[h]
\centering
\includegraphics[width=\columnwidth]{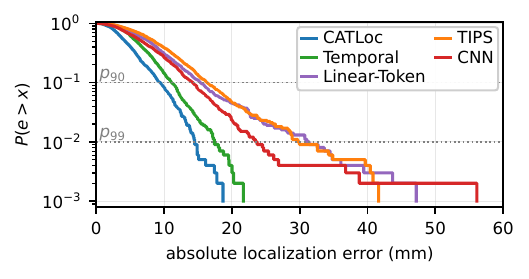}
\caption{Complementary CDF of the absolute localization error at $N = 5$.}
\label{fig:ccdf}
\end{figure}

Table~\ref{tab:main} compares the five architectures at a window length of $N = 5$, where all models are evaluated on the same $994$ windows. Fig.~\ref{fig:ccdf} shows the corresponding error distributions. 

\begin{table}[htbp]
\centering
\caption{Localization error (mm) at $N = 5$, evaluated on the same $994$ test windows for all models.}
\label{tab:main}
\setlength{\tabcolsep}{4pt}
\begin{tabular}{lrrrrrr}
\toprule
Model & max & $p_{99}$ & $p_{95}$ & median & MAE & RMSE \\
\midrule
\textbf{A: \ac{cat} (ours)}  & \textbf{18.7} & \textbf{14.4} & \textbf{11.3} & \textbf{4.2} & \textbf{5.0} & \textbf{5.9} \\
B: Temporal       & 21.7 & 17.3 & 12.7 & 5.9 & 6.5 & 7.4 \\
C: Linear-Token   & 47.2 & 30.8 & 18.9 & 7.7 & 8.8 & 10.4 \\
D: TIPS~\cite{tips} & 41.6 & 29.0 & 19.7 & 8.6 & 9.5 & 11.1 \\
\midrule
E: \ac{cnn}            & 56.1 & 23.2 & 16.8 & 6.7 & 7.7 & 9.3 \\
\bottomrule
\end{tabular}
\end{table}

\ac{cat} achieves the lowest error across the entire distribution, with a median of $4.2$\,mm, a $95$th percentile of $11.3$\,mm, and a maximum error of $18.7$\,mm shows how combining spatial and temporal context improves localization performance, over other approaches. A numerical analysis in Table~\ref{tab:main} shows that removing cross-array attention ($A\xrightarrow{}B$) raises the median to $5.9$\,mm, the $p_{95}$ to $12.7$\,mm, and the MAE to $6.5$\,mm. Additionally removing the per-array tokenizer ($B\xrightarrow{}C$) raises the median to $7.7$\,mm and the MAE to $8.8$\,mm. The remaining differences, mainly the causal mask and the post-\ac{ln} blocks ($C\xrightarrow{}D$), together account for an increase of MAE to $9.5$\,mm.

Per-array tokenization ($C\xrightarrow{}B$) contributes about $50\%$ more than cross-array attention ($B\xrightarrow{}A$), with both exhibiting significant improvements to localization. Additionally, C performs worse than E, despite observing five snapshots to the \ac{cnn}'s one snapshot. Preserving per-array structure within a single snapshot is thus more important than temporal context over a window that has discarded it, which is consistent with~\cite{11313538}. This deficit is not recovered by the temporal stage. 

Model E shows a competitive median of $6.7$\,mm, better than both C and D. However, its maximum error of $56.1$\,mm is the largest in Table \ref{tab:main}, more than twice that of either transformer with the per-array tokenizer. A single snapshot is thus usually sufficient and occasionally very poor, which is precisely the failure mode the observation window is intended to suppress.

\subsection{Effect of the Observation Window}
\label{subsec:observation_window}
\begin{figure}[htbp]
\centering
\includegraphics[width=\columnwidth]{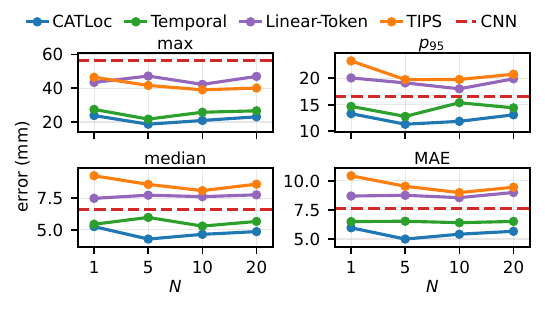}
\caption{Localization error versus observation-window length $N$, evaluated on the $979$ scored records common to every run.}
\label{fig:sweep}
\end{figure}

Fig.~\ref{fig:sweep} shows the localization accuracy as a function of the window length $N$ for the four windowed-architectures, each trained from scratch for every value of $N$. As the \ac{cnn} observes only a single snapshot, it is independent of $N$ and is shown as a constant reference line. All curves are computed on the $979$ scored records common to every run (Section~\ref{sec:setup}).

Three observations can be drawn as follows:
\begin{enumerate}
    \item The benefit of temporal context saturates quickly and then reverses. \ac{cat} reaches its lowest MAE at $N = 5$ ($4.99$ against $5.41$\,mm at $N = 10$), and $N = 20$ is worse than $N = 10$ for all four windowed-models.
    \item The observation window acts mainly on the tail of error. At $N = 5$ \ac{cat} improves the median by $2.5$\,mm relative to the \ac{cnn}, while the maximum error reduces from $56.1$ to $18.7$\,mm, a reduction of $66\%$. This is consistent with the intended role of the additional snapshots, namely, to smooth per-snapshot ambiguities.
    \item At every $N$, for median, $p_{95}$, and MAE metrics, the performance trend follows: \ac{cat} $>$ Temporal $>$ Linear-Token $>$ \ac{tips}. Only the maximum error, a single order statistic, reorders neighboring models at individual window lengths.
\end{enumerate}

\vspace{-0.3cm}
\subsection{Inference Latency}
\label{subsec:inference}
Table~\ref{tab:latency} reports the inference latency of every model in streaming operation, where one window is processed at a time as each new snapshot arrives, as when tracking a single \ac{ue}. Latency is measured on CPU (AMD Ryzen 7 PRO 6850HS) with PyTorch on $8$ threads, one per physical core, under the performance governor. Each value is the average over three repetitions of $45$ calls per model, interleaved across models, and differs by at most $9\%$ between repetitions.

\begin{table}[h]
\centering
\caption{Average streaming inference latency (ms) per position estimate on CPU, with window length $N$.}

\label{tab:latency}
\setlength{\tabcolsep}{4pt}
\begin{tabular*}{\columnwidth}{@{\extracolsep{\fill}}lrrrr}
\toprule
\textbf{Model} & \textbf{N = 1} & \textbf{N = 5} & \textbf{N = 10} & \textbf{N = 20} \\
\midrule
\textbf{A: \ac{cat} (ours)}  & 4.2 & 4.9 & 6.1 & 8.3 \\
B: Temporal         & 3.2 & 3.6 & 4.3 & 6.0 \\
C: Linear-Token     & 2.4 & 2.7 & 3.0 & 2.9 \\
D: \ac{tips}~\cite{tips} & 2.3 & 2.6 & 2.9 & 2.8 \\
\midrule
E: \ac{cnn} (single snapshot) & \multicolumn{4}{c}{\textbf{2.2}} \\
\bottomrule
\end{tabular*}
\end{table}

At $N = 5$, A estimates a position in $4.9$\,ms, and the \ac{csi} preprocessing of Section~\ref{sec:system} adds a further $0.37$\,ms for the full window, thus needing $5.3$\,ms for an end-to-end estimate. The latency grows with the window length, since the tokenizer and the cross-array stage process all $N \cdot U$ array slices of the window, but model inference remains below $10$\,ms at every window length considered, reaching $8.3$\,ms at $N = 20$.

Cross-array attention accounts for most of the latency difference between A and its ablations. The models with a flat tokenizer (C, D) are the fastest windowed models, at $2.3$ to $3.0$\,ms for every $N$, and single-snapshot E takes $2.2$\,ms, but are also the least accurate. In our simulations, longer windows further add latency without improving accuracy. For A, $N = 5$ is both the most accurate window and faster than $N = 10$ ($4.9$ against $6.1$\,ms), making it the preferred operating point.

\section{Conclusion}
\label{conclusion}

In this paper, we presented \ac{cat}, a Transformer for \ac{csi}-based indoor localization with distributed antenna arrays that combines per-array tokenization, attention across the arrays within each snapshot, and attention over a short window of snapshots. On a predefined trajectory in a ray-traced indoor environment, \ac{cat} achieved the lowest error over nearly the entire distribution, reducing the \ac{mae} from 9.5\,mm to 5.0\,mm and \ac{rmse} from 11.1\,mm to 5.9\,mm, relative to the \ac{tips} \ac{sota} model. \ac{cat}, with a window of five snapshots, reduced the maximum error of a single-snapshot \ac{cnn} by $66\%$. \ac{cat} demonstrates that leveraging spatial context on top of temporal context improves localization performance. An ablation ladder attributes the largest share of this gain to per-array tokenization ($\approx50\%$), followed by cross-array attention ($\approx34\%$), and shows that a flat per-snapshot embedding loses enough information to fall behind a single-snapshot \ac{cnn} (\ac{mae} 8.8\,mm to 7.7\,mm), despite its temporal context. With an average inference time of $\approx5$\,ms on CPU at the preferred window length of five snapshots, the model remains lightweight enough for real-time deployment.

\balance
\bibliographystyle{IEEEtran}
\bibliography{references}
\vspace{12pt}

\end{document}